\documentclass[conference,letterpaper]{IEEEtran}
\IEEEoverridecommandlockouts
\usepackage[utf8]{inputenc}
\usepackage[T1]{fontenc}
\usepackage{url}
\usepackage{ifthen}
\usepackage{cite}
\usepackage[cmex10]{amsmath}
\usepackage{amssymb}
\usepackage{tikz}
\DeclareMathOperator{\diam}{diam}
\newtheorem{thm}{Theorem}\newtheorem{lem}[thm]{Lemma}
\newtheorem{cor}{Corollary}
\begin{document}
\title{{\spaceskip=.17em A Graph Minor Characterization of Coding Advantage}\\ in Undirected Multiple-Unicast Networks}
\author{\IEEEauthorblockN{Sirui Liu\textsuperscript{1,2}, Zongpeng Li\textsuperscript{2,1}\thanks{Corresponding author Zongpeng Li (\texttt{zongpeng@tsinghua.edu.cn}).}, and Baochun Li\textsuperscript{3}}
\IEEEauthorblockA{\textsuperscript{1}Tsinghua University, Beijing, China\\
\textsuperscript{2}Quan Cheng Laboratory, Shandong, China\\
\textsuperscript{3}University of Toronto, Toronto, ON, Canada}}
\maketitle\thispagestyle{empty}
\begin{abstract}
Network coding allows intermediate nodes to combine independent messages from different unicast sessions, whereas fractional routing can only split and forward them. The multiple-unicast conjecture held that fractional routing could achieve every rate vector attainable by coding in any undirected network. Recent counterexamples show that coding can strictly outperform routing even on planar graphs. We characterize the finite simple undirected graphs that admit such a coding advantage in terms of graph minors. First, every such graph contains a \(K_{3,3}-e\) minor. Our proof combines a decomposition of graphs excluding this minor, an analysis of shortest paths, and a known transcript inequality. Second, if a minor admits a coding advantage, so does the original graph. Thus finitely many forbidden minors characterize the graphs on which fractional routing is always optimal. Combining this characterization with a recent planar counterexample, we prove the existence of a deterministic \(O(n)\)-time algorithm to decide whether an \(n\)-vertex simple undirected graph admits a coding advantage. We also used Lean~4 for formal verification.
\end{abstract}

\section{Introduction}\label{sec:intro}
In an undirected multiple-unicast network, each session carries an independent message from its source to its destination. Both directions share the capacity of each edge. Fractional routing splits traffic across paths and forwards the pieces. Network coding lets relays jointly encode messages from different sessions. Li and Li~\cite{ll} and Harvey et al.~\cite[Conj.~1]{hkl} independently conjectured that in every undirected network, fractional routing can achieve every rate vector attainable by coding.

This multiple-unicast conjecture would imply lower bounds on circuit size for integer multiplication~\cite{afkl} and I/O complexity for external-memory integer sorting~\cite{fhls}. Zhang et al.~\cite{zll} and Braverman and He~\cite{bh} recently refuted it. Li et al.~\cite{lll} used such a counterexample to speed up external-memory integer sorting.

These counterexamples lead us to ask which topologies guarantee equal coding and routing capacity regions. A finite simple undirected graph \(G\) \emph{admits a coding advantage}, or is a counterexample to the conjecture, if for some nonnegative edge capacities and some finite list of unicast sessions, coding achieves a rate vector that fractional routing cannot.

A \textbf{minor} of \(G\) is a graph \(H\) obtained by deleting vertices or edges and contracting edges. Contraction identifies the endpoints, discards loops and merges parallel edges.

We identify a minor that every graph admitting a coding advantage must contain. We then characterize the graphs on which fractional routing is always optimal by finitely many forbidden minors and prove that a deterministic \(O(n)\)-time test for an advantage exists for \(n\)-vertex simple undirected graphs.

\subsection{A Necessary Minor for Coding Advantage}
Previous results on the optimality of fractional routing in planar networks have largely relied on restrictions on terminal locations. In the \(k\)-hole setting, one can choose \(k\) faces of a fixed embedding so that each session has both terminals on the boundary of one chosen face. With one or two holes, the cut condition suffices for fractional routing~\cite{os,oka2}. With three holes, the cut condition need not suffice, yet fractional routing remains optimal~\cite[Th.~5]{metric}. Without terminal restrictions, Zhang's planar counterexamples~\cite{planar} show that planarity alone cannot rule out an advantage.

We use graph minors to seek a topological condition that guarantees optimality for arbitrary capacities and terminal locations (see~\cite{yinmc} for multicast). By Wagner's theorem~\cite{wagner}, planar graphs are exactly those excluding both \(K_5\) and \(K_{3,3}\) as minors. Zhang's examples exclude both minors yet admit a coding advantage. We prove that deleting one edge from \(K_{3,3}\) gives a graph \(K_{3,3}-e\) whose exclusion alone guarantees that fractional routing is always optimal.

\begin{thm}[Necessary minor]\label{th:main}
If a finite simple undirected graph \(G\) has no \(K_{3,3}-e\) minor, coding and fractional routing have the same capacity region for all nonnegative edge capacities and every finite list of unicast sessions on \(G\).
\end{thm}
Equivalently, a coding advantage requires a \(K_{3,3}-e\) minor. Zhang's planar examples~\cite{planar} preclude replacing it by \(K_{3,3}\) in Theorem~\ref{th:main}. Theorem~\ref{th:main} also covers nonplanar graphs such as \(K_5\), which has too few vertices for this minor.

\subsection{Deciding Coding Advantage from the Topology}
The \(K_{3,3}-e\) minor in Theorem~\ref{th:main} is necessary but insufficient. Yin et al.~\cite[Cor.~2]{reduction} ruled out a coding advantage on graphs with at most six vertices, including \(K_{3,3}-e\). To obtain an exact characterization, we use their contraction idea~\cite[Secs.~IV and~V]{reduction} to lift counterexamples from minors. The idea is to assign zero capacity to deleted edges and sufficiently large finite capacities to contracted edges.

\begin{thm}[Minor monotonicity]\label{th:mono}
A finite simple undirected graph \(G\) admits a coding advantage if one of its minors does.
\end{thm}
We formalized the proofs of Theorems~\ref{th:main}--\ref{th:rec} in Lean~4.\footnote{\label{fn:lean}\texttt{https://github.com/rtyu-1/8-node-lean/tree/k33-e}} The proof of Theorem~\ref{th:rec} assumes five external results, including the graph minor theorem.

A counterexample is \emph{minor-minimal} if no proper minor admits a coding advantage. Every counterexample contains a minor-minimal counterexample as a minor. Conversely, any graph containing one admits a coding advantage by Theorem~\ref{th:mono}. No two nonisomorphic minimal counterexamples are minors of one another. By the Robertson--Seymour graph minor theorem~\cite{rs}, only finitely many exist up to isomorphism.

Combining this finite characterization with Zhang's planar example~\cite{planar} yields a linear-time recognition algorithm. By graph minor theory~\cite{rsv,bod}, every graph of treewidth above some constant \(w\) contains this example as a minor and hence admits an advantage by Theorem~\ref{th:mono}. Only graphs of treewidth at most \(w\) need to be tested for the finitely many minor-minimal counterexamples. Testing the treewidth bound and finding a fixed minor at bounded treewidth both take linear time~\cite{bod,bodlin}.

\begin{thm}[Linear-time recognition]\label{th:rec}
There is a finite family \(\mathcal F\) such that a finite simple undirected graph \(G\) admits a coding advantage if and only if it contains a member of \(\mathcal F\) as a minor. A deterministic \(O(n)\)-time algorithm exists to decide this property for \(n\)-vertex simple undirected graphs.
\end{thm}
Theorem~\ref{th:rec} is an existence result for the algorithm, since the full list of minimal counterexamples is still unknown. In contrast, for directed acyclic networks with given capacities and sessions, \cite[Th.~7b]{dag} reports that deciding whether coding can achieve a common rate strictly above the maximum under fractional routing is undecidable.

\subsection{Proof Idea for the Necessary Minor}
Li and Li~\cite[Sec.~3.2]{ll} reduced rate comparisons to communication costs. Use each edge's nonnegative price per bit as its length. For Theorem~\ref{th:main} it suffices to show that every code costs at least as much as sending each message along a shortest path~\cite{iri,ok}.

A \textbf{separating pair} \(u,v\) disconnects a connected graph when deleted with its incident edges. Suppose a minimal counterexample excludes \(K_{3,3}-e\). Using graph decomposition results~\cite{ht,gm,ding,seymour}, we show that repeated splits at separating pairs and local replacements leave just three types of components.

\begin{figure}[!ht]
\centering
\begin{tikzpicture}[x=1mm,y=1mm,font=\small]
\def\R{8.15}
\pgfmathsetmacro{\a}{\R*cos(30)}
\pgfmathsetmacro{\b}{\R/2}
\pgfmathsetmacro{\c}{\b/tan(36)}
\pgfmathsetmacro{\s}{\b/sin(36)}
\newcommand{\WheelLeft}{%
  \coordinate (h) at (-\a,0);
  \foreach \ang in {30,90,150,210,270,330}{
    \coordinate (w\ang) at ([shift={(\ang:\R mm)}]h);
    \draw (h)--(w\ang);
  }
  \draw (w30)--(w90)--(w150)--(w210)--(w270)--(w330);
  \foreach \ang in {90,150,210,270} \fill (w\ang) circle (1.4pt);
  \fill (h) circle (1.4pt) node[right=1.65mm] {\(h\)};
}
\newcommand{\CycleRight}{%
  \coordinate (o) at (\c,0);
  \foreach \ang in {144,72,0,-72,-144}
    \coordinate (p\ang) at ([shift={(\ang:\s mm)}]o);
  \draw (p144)--(p72)--(p0)--(p-72)--(p-144);
  \foreach \ang in {72,0,-72} \fill (p\ang) circle (1.4pt);
}
\newcommand{\EndsUV}{%
  \fill (0,\b) circle (1.4pt) node[above=1pt] {\(u\)};
  \fill (0,-\b) circle (1.4pt) node[below=1pt] {\(v\)};
}
\begin{scope}[shift={(0,23.1)}]
  \WheelLeft \CycleRight
  \draw (0,\b)--(0,-\b);
  \EndsUV
  \node[left] at (-24,6.05) {Rim};
  \draw[->,>=stealth] (-23.6,6.05)--(-11.05,6.05);
  \node[left] at (-24,0) {Hub};
  \draw[->,>=stealth] (-23.6,0)--(-7.95,0);
  \node[left] at (-24,-6.05) {Spoke};
  \draw[->,>=stealth] (-23.6,-6.05)--(-12,-6.05)--(-10.8,-2.45);
  \draw (17,3.1)--(23.8,3.1) node[right=1pt] {Real edge};
  \draw[dotted] (17,-3.1)--(23.8,-3.1) node[right=1pt] {Virtual edge};
\end{scope}
\node[left=1.4mm] at (0,11.55) {Graph \(G\)};
\draw[->,>=stealth] (0,14.15)--(0,8.95);
\node[right=1.4mm] at (0,11.55) {Split at \(u,v\)};
\begin{scope}[shift={(-17.6,0)}]
  \WheelLeft
  \draw[dotted] (0,\b)--(0,-\b) node[midway,right] {\(e_1\)};
  \EndsUV
  \node at (-\a,-11.3) {Wheel};
\end{scope}
\begin{scope}
  \draw[dotted] (0,\b) .. controls (-6,\b) and (-6,-\b) .. (0,-\b) node[midway,left] {\(e_1\)};
  \draw[dotted] (0,\b) .. controls (6,\b) and (6,-\b) .. (0,-\b) node[midway,right] {\(e_2\)};
  \draw (0,\b)--(0,-\b);
  \EndsUV
  \node at (0,-11.3) {Three parallel edges};
\end{scope}
\begin{scope}[shift={(17.6,0)}]
  \CycleRight
  \draw[dotted] (0,\b)--(0,-\b) node[midway,left] {\(e_2\)};
  \EndsUV
  \node at ({(\c+\s)/2},-11.3) {Cycle};
\end{scope}
\end{tikzpicture}
\caption{Splitting $G$ at $u,v$. Virtual edges with matching labels form pairs. Each has length $d_G(u,v)$ and can replace detours outside its component, preserving all internal distances. For a vertex in the wheel and one in the cycle, add their distances to $u$, repeat for $v$, and take the smaller sum to recover their distance in $G$.}
\label{fig:wheel-split}
\end{figure}
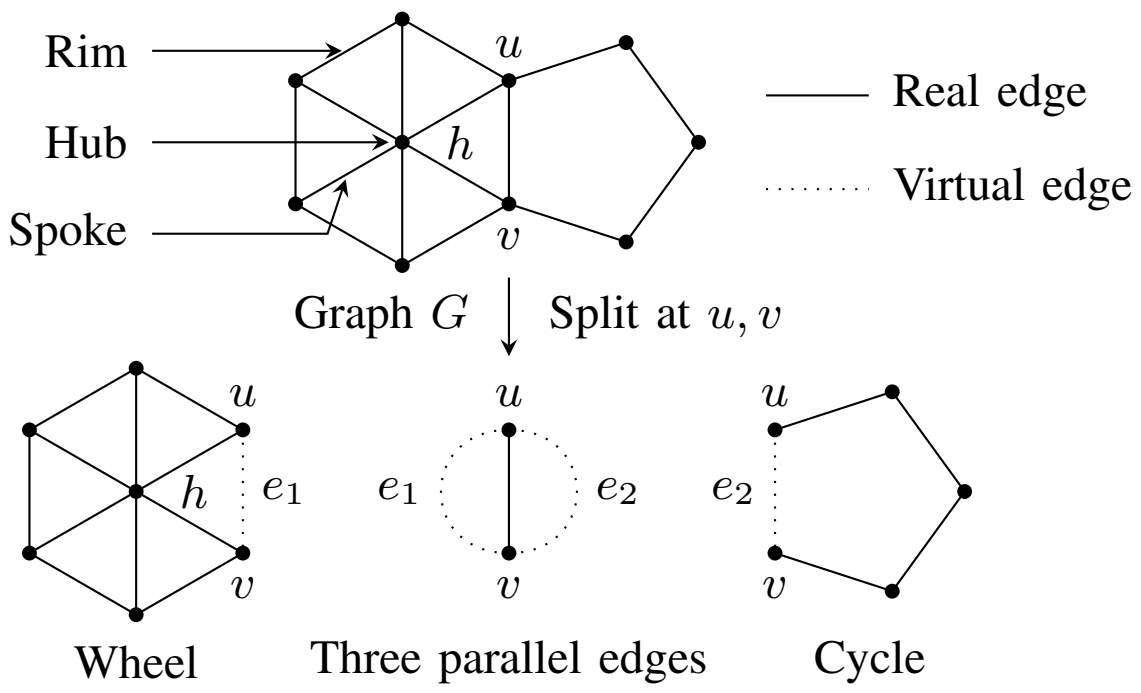

In Fig.~\ref{fig:wheel-split}, deleting \(u,v\) separates the two sides. On each side a \textbf{virtual edge} \(uv\) represents a path through the other. The five edges on the right form a cycle. The wheel on the left consists of a cycle (the rim) and a hub \(h\) joined to every rim vertex by a spoke. The three middle edges are parallel, all joining \(u\) to \(v\).

The difficulty is to bound costs across components. In Fig.~\ref{fig:wheel-split}, every path from the wheel to the cycle uses \(u\) or \(v\). If the source is closer to \(u\) and the destination to \(v\), adding the two nearest distances underestimates their distance.

Crucially, other components attach to a wheel only along its rim. Inspired by three-hole metric decompositions~\cite{metric,kar94,karthree}, we express all wheel distances simultaneously as a nonnegative linear combination of cut metrics and \(K_{2,3}\)-metrics. The cyclic order of attachments lets us count the full original distance of each session across components in the cost bound. The transcript inequality~\cite[Lemma~4]{eight} then gives Theorem~\ref{th:main}.
\section{Deciding Coding Advantage from the Topology}\label{sec:minor}
\subsection{Preliminaries}\label{sec:model}
Let \(G=(V,E)\) be finite, simple and undirected with capacities \(c_e\ge0\). Session \(i\) in \(D=((s_i,t_i))_{i=1}^k\) sends \(X_i\) at rate \(r_i\) from \(s_i\) to \(t_i\ne s_i\). Messages are independent and uniformly distributed. Sessions may share endpoints.

\textbf{Network coding.} A fixed schedule specifies the sender and receiver at each step. Each symbol depends only on the sender's source messages and symbols received so far. Destinations must recover their messages~\cite[Sec.~III]{eight}.

\textbf{Fractional routing.} Session \(i\) splits \(r_i\) among \(s_i\)--\(t_i\) paths along which nodes forward message fragments. For either scheme, the average transmission rates in the two directions of \(e\) sum to at most \(c_e\).

\textbf{Capacity regions.} For fixed \(G,c,D\), let \(\mathcal C_{\rm NC}\) and \(\mathcal C_{\rm MCF}\) be the closures of the sets of rate vectors \(r=(r_1,\ldots,r_k)\) achievable by coding and fractional routing, respectively. Routing is a special case of coding, so \(\mathcal C_{\rm MCF}\subseteq\mathcal C_{\rm NC}\). In undirected networks, zero-error and vanishing-error coding yield the same capacity region~\cite[Cor.~2]{le}, \cite[App.~A-B]{eight}.

\subsection{Minor Monotonicity of Coding Advantage}
\begin{IEEEproof}[Proof of Theorem~\ref{th:mono}]
Lift a counterexample on a minor \(H\) to \(G\) one step at a time. Undo deletions by giving restored edges zero capacity.

To undo the contraction of \(uv\) to \(w\), move all terminals at \(w\) to \(u\) and let \(u\) simulate \(w\). For each edge of \(H\), retain one original edge of the same capacity. Each symbol sent or received via \(v\) crosses \(uv\) once, so the sum of capacities incident to \(w\) suffices for \(uv\). Set all other capacities to zero.

Any routing projects back to \(H\) by contracting \(uv\) and removing cycles, even under uniform capacity scaling. Thus the advantage persists, and taking a minor cannot increase the supremum of the minimum capacity factor needed for routing to match coding.
\end{IEEEproof}

The proof of Theorem~\ref{th:mono} assigns zero capacity to unused edges. If capacities are prescribed, we can fill the spare capacity with independent one-hop sessions while preserving a coding advantage.

\begin{cor}\label{cor:positive}
If a minor of \(G\), possibly \(G\) itself, admits a coding advantage, then for every assignment of strictly positive edge capacities on \(G\), some finite list of unicast sessions yields a coding advantage. In particular, this holds for unit capacities.
\end{cor}
\begin{IEEEproof}
By Theorem~\ref{th:mono}, \(G\) admits a coding advantage. In a connected component with such an advantage, choose capacities \(b\) and a rate vector \(r\) achievable by coding but infeasible for routing. By multicommodity flow duality~\cite{iri,ok}, some nonnegative edge lengths \(\ell\) with shortest-path distances \(d\) satisfy
\begin{equation}\label{eq:gap}
D_0:=\sum_i r_i d(s_i,t_i)>b\cdot\ell.
\end{equation}
Reducing each \(\ell_{uv}\) to \(d(u,v)\) preserves distances and cannot increase the right-hand side.

For prescribed capacities \(c>0\), choose \(0<t\le1\) such that \(tb\le c\). Run the scaled code at rates \(tr\) on capacities \(tb\). On each edge \(e\), send an independent message directly at rate \(c_e-tb_e\). Since each edge is a shortest path between its endpoints, any routing of the combined sessions would cost at least
\begin{equation}\label{eq:scaled}
tD_0+(c-tb)\cdot\ell=c\cdot\ell+t(D_0-b\cdot\ell)>c\cdot\ell.
\end{equation}
This exceeds the total cost allowed by \(c\).
\end{IEEEproof}

\subsection{A Linear-Time Recognition Algorithm}
\begin{IEEEproof}[Proof of Theorem~\ref{th:rec}]
By Theorem~\ref{th:mono} and the graph minor theorem~\cite{rs}, the minor-minimal counterexamples form a finite family \(\mathcal F\) up to isomorphism. Treewidth above \(w\) forces the planar example~\cite{planar} as a minor (Section~\ref{sec:intro}-B).

A simple graph of treewidth at most \(w\) has at most \(wn\) edges. Scan the adjacency lists and accept as soon as the edge count exceeds \(wn\). Otherwise test whether the treewidth exceeds \(w\). If so, accept. If not, accept exactly when \(G\) contains a minor in \(\mathcal F\). The total time is \(O(n)\)~\cite{bod,bodlin}.
\end{IEEEproof}

\section{Structure of Graphs Excluding \(K_{3,3}-e\)}\label{sec:structure}
\subsection{From Throughput to Communication Cost}\label{sec:cost}
For Theorem~\ref{th:main} we need \(\mathcal C_{\rm NC}\subseteq\mathcal C_{\rm MCF}\) for all edge capacities. By Li and Li~\cite{ll}, we can equivalently compare communication costs at fixed rates without capacity constraints~\cite[App.~B]{reduction}.

For edge prices \(\ell_e\ge0\) per bit, let \(d=d_\ell\) be the shortest-path semimetric on each component. Shortest paths minimize routing cost. We must show that no coding protocol costs less at the same rates. Reducing \(\ell_{uv}\) to \(d(u,v)\) preserves distances and cannot raise coding cost, so assume \(\ell_{uv}=d(u,v)\).

\setlength{\abovedisplayskip}{5pt plus 3pt minus 2pt}
\setlength{\belowdisplayskip}{\abovedisplayskip}
\setlength{\belowdisplayshortskip}{\abovedisplayskip}
\spaceskip=.25em plus .22em minus .10em
\subsection{Structure of a Minimal Counterexample}
Let \(J=K_{3,3}-e\). If Theorem~\ref{th:main} fails, take a minor-minimal counterexample \(G\) excluding \(J\). It has at least nine vertices by~\cite[Th.~1]{eight}.

If \(G\) were disconnected, some component would be a counterexample. A \textbf{cut vertex} disconnects a graph upon deletion. By the cut-vertex decomposition~\cite{reduction,interaction}, some piece at such a vertex would still be a counterexample. Both contradict minimality. Thus \(G\) is 2-connected, being connected with at least three vertices and no cut vertex.

In the Hopcroft--Tarjan decomposition~\cite{ht}, \cite[Sec.~3]{gm}, original edges are \textbf{real edges}. Each split partitions the current edges into two sides of at least two edges each, meeting exactly at \(u,v\). Add paired \textbf{virtual edges} \(uv\), one on each side representing the other. After all splits, merge adjacent cycles and likewise adjacent parallel bundles, deleting the intervening pairs.

The \textbf{decomposition tree} has one node per component and one edge per remaining pair. Each tree edge corresponds to a separating pair in \(G\). Each component has at least three edges and is a cycle, a parallel bundle on two vertices or a simple 3-connected graph (at least four vertices, connected after deleting any one or two).

To combine cost bounds along the tree, we locate the virtual edges in each 3-connected component. We replace selected real triangles by stars joining a new center to all three vertices.

\begin{lem}[Decomposition of a minimal counterexample]\label{lem:structure}
After suitable triangle-to-star replacements, \(G\) decomposes into a tree of cycles, bundles of parallel edges and wheels joined by paired virtual edges. Wheels meet other components only along their rims. The replacements preserve distances between original vertices and simulate the original protocol at the same cost.
\end{lem}
\begin{IEEEproof}
We first show how to obtain each 3-connected component as a minor of \(G\). Fix any 3-connected component \(C\) in the decomposition. Each virtual edge \(e=uv\) of \(C\) represents a subgraph \(H_e\) outside \(C\). We obtain \(H_e\) by reassembling all the components on the other side of \(e\) in the decomposition tree and deleting the virtual edge paired with \(e\). Since the components form a tree joined along separating pairs, each \(H_e\) meets \(C\) only at \(u,v\), and the subgraphs for distinct virtual edges are disjoint outside \(C\).

Expanding a virtual edge restores at least two edges, so each \(H_e\) contains at least two real edges. Since \(G\) is simple, \(H_e\) contains a real edge \(f\) other than \(uv\). Adding the paired virtual edge \(uv\) back to \(H_e\) gives one of the split graphs of \(G\) at this separating pair. Each split graph is 2-connected~\cite[Sec.~3]{gm}. Any two edges of a 2-connected graph lie on a common cycle. Deleting the virtual edge from a cycle containing it and \(f\) gives a simple \(u\)--\(v\) path \(P_e\) in \(H_e\) through \(f\). This path has at least two edges.

Thus for each virtual edge of \(C\) we have found an external path \(P_e\) of at least two edges, and these paths are internally vertex-disjoint. To subdivide an edge once is to replace it by a two-edge path. Retain in \(G\) only the real edges of \(C\) and the paths \(P_e\). Contracting each \(P_e\) to a single edge shows that \(C\) itself is a minor of \(G\). For any subset of the paths, contract each selected path to two edges and each remaining path to one edge. Thus subdividing any subset of the virtual edges of \(C\) once each still gives a minor of \(G\), which therefore has no \(J\) minor.

\textbf{Step 1. Show that \(C\) is a wheel, a triangular prism, \(K_5-e\) or \(K_5\).} We regard \(K_4\) as the smallest wheel. Since \(K_{3,3}\) contains \(J\), \(C\) has no \(K_{3,3}\) minor. If \(C\) is not a wheel, it therefore has a triangular prism or \(K_5-e\) as a minor by~\cite[Prop.~3.1]{ding}. By Seymour's splitter theorem~\cite{seymour}, \cite[Th.~2.2]{ding}, if a simple 3-connected graph \(H\not\cong K_4\) is a proper minor of a simple 3-connected nonwheel \(C\), then \(C\) has a minor obtained from \(H\) by adding an edge or splitting a vertex. To split a vertex of degree at least four, replace it by two adjacent vertices, partition its neighbors into two sets of size at least two and join each new vertex to the neighbors in its respective set. To show that \(C\) must be one of the three nonwheels listed above, it therefore suffices to check that every single edge addition or vertex split starting from the prism, \(K_5-e\) or \(K_5\) produces a \(J\) minor, except for the addition completing \(K_5-e\) to \(K_5\).

A graph on six vertices contains \(J\) if its vertices can be partitioned into two triples with at most one edge missing between them. Label the triangles of the prism \(abc,a'b'c'\) and its matching edges \(aa',bb',cc'\). Every vertex has degree three, so none can be split. By symmetry, it suffices to add \(ab'\). Then only \(ba'\) is missing between \(\{a,b,c'\}\) and \(\{c,b',a'\}\), giving \(J\). In \(K_5-e\) or \(K_5\), split any degree-four vertex into adjacent vertices \(x,y\) inheriting the respective pairs \(P,Q\) of old neighbors. The only possible missing edge between \(\{x\}\cup Q\) and \(\{y\}\cup P\) is the edge originally missing in \(K_5-e\), so again we obtain \(J\). Thus the only single step avoiding \(J\) completes \(K_5-e\) to \(K_5\), to which no edge can be added. If \(K_5\) were still a proper minor of \(C\), another application of the splitter theorem would give a contradiction. For a formal verification of the classification, see the repository in footnote~\ref{fn:lean}.

\textbf{Step 2. Determine which edges can be virtual in each type of component.} We now use the subdivision property above to rule out virtual edges in certain positions, one type of component at a time.

Consider \(K_4\) and the larger wheels first. Subdividing two opposite edges of \(K_4\) once each gives exactly \(J\), so any two virtual edges in \(K_4\) must meet. In a wheel with at least four rim vertices, suppose a spoke \(hv\) is virtual. Let \(s,t\) be the two neighbors of \(v\) on the rim. Subdivide \(hv\) once and contract the rim arc from \(s\) to \(t\) avoiding \(v\) to a two-edge path. Retaining these two paths and the edges \(hs,ht,vs,vt\) gives \(K_4\) with two opposite edges subdivided once each, namely \(J\), a contradiction. Hence only rim edges can be virtual in such a wheel.

Next consider \(K_5\) and \(K_5-e\). Suppose \(uv\) is virtual. Subdivide it once at a new vertex \(z\) and label the other three original vertices \(r,s,t\). In \(K_5-e\), if the missing edge is incident with \(u\) or \(v\), name its other endpoint \(r\). Otherwise name the missing edge \(st\). Now only \(rz\) is missing between \(\{u,v,r\}\) and \(\{z,s,t\}\), giving \(J\), a contradiction. Thus neither \(K_5\) nor \(K_5-e\) can have a virtual edge. If either occurred in the decomposition, it would be all of \(G\), contrary to \(|V(G)|\ge 9\).

Finally consider the triangular prism. If a triangle edge is virtual, we may take it to be \(ab\) by symmetry. Subdivide it once at a new vertex \(z\) and contract \(aa'\) to \(w\). Only \(c'z\) is missing between \(\{w,b,c'\}\) and \(\{c,b',z\}\), giving \(J\), a contradiction. Hence only the three matching edges can be virtual, and both triangles consist entirely of real edges.

\textbf{Step 3. Replace triangles of real edges by stars and verify that distances and communication costs are preserved.} The first two steps leave only wheels with at least four rim vertices, \(K_4\) and the triangular prism as possible 3-connected components. In \(K_4\), if a triangle contains all the virtual edges, take it as the rim. Otherwise, since the virtual edges meet pairwise, there are exactly three, all incident with one vertex \(v\). Replacing the opposite triangle of real edges by a star gives three two-edge paths between \(v\) and the new center. In the prism, replacing both triangles of real edges by stars gives three paths of three edges each between the two new centers. In both cases the replacements involve only real edges, and the three paths have the same pair of endpoints. Add one virtual edge to each path to form a cycle and put the three paired virtual edges in a bundle of parallel edges. The decomposition tree now consists only of cycles, bundles of parallel edges and wheels attached along their rims.

For each triangle \(abc\) of real edges that we replace, let \(x\) be the new center and set
\begin{subequations}\label{eq:star}
\begin{align}
\ell_{xa}&=\frac{\ell_{ab}+\ell_{ac}-\ell_{bc}}{2},\label{eq:star-a}\\
\ell_{xb}&=\frac{\ell_{ab}+\ell_{bc}-\ell_{ac}}{2},\label{eq:star-b}\\
\ell_{xc}&=\frac{\ell_{ac}+\ell_{bc}-\ell_{ab}}{2}.\label{eq:star-c}
\end{align}
\end{subequations}
Since \(\ell_{uv}=d_\ell(u,v)\), the triangle inequality makes all new edge lengths nonnegative. The lengths of any two arms of the star sum to the length of the corresponding original edge. Thus rerouting a path in the original graph through \(x\) gives a walk of equal length in the new graph. This walk contains a path of no greater length between the same endpoints. Conversely, on a simple path between original vertices through \(x\), we can replace the two edges entering and leaving \(x\) by the original edge. Hence distances between original vertices are unchanged.

For each transmission on a triangle edge in the original protocol, have \(x\) forward the symbols one at a time. For a similar path replacement in the capacity model, see Lemma~3 in the full version of~\cite{le}. By~\eqref{eq:star-a}--\eqref{eq:star-c}, the costs of sending each symbol over the two arms sum to its cost on the original edge. Thus the new graph can simulate the original protocol at the same communication cost.
\end{IEEEproof}
\section{Communication Costs Across Components}\label{sec:join}
To charge a session crossing a separating pair its full distance, we represent its remote terminal locally and then combine the cost bounds from the two sides.

\subsection{Representing External Distances by Auxiliary Vertices}\label{sec:aux}
A remote vertex \(y\) affects distances on the left of Fig.~\ref{fig:wheel-split} only through \(d(u,y),d(v,y)\). We separate the choice of exit from the length common to both routes.

\textbf{Construction.} Write \(d\) for distance in the whole graph and \(L=d(u,v)\). On the left keep a virtual edge \(e=uv\) of length \(L\). It can replace any detour through the right side, so distances on the left still agree with \(d\). To represent the difference between the two route lengths, put
\begin{equation}\label{eq:aux}
a=\tfrac12\bigl(L+d(u,y)-d(v,y)\bigr),\qquad b=d(u,y)-a.
\end{equation}
The triangle inequalities give \(0\le a\le L\) and \(b\ge0\). On the left add a path \(uzv\) of lengths \(a,L-a\) and write \(d_a\) for the resulting distance. The new path has the same length as the virtual edge, so old distances are unchanged. A path to \(z\) must pass through \(u\) or \(v\), giving \(d_a(x,z)=\min\{d(x,u)+a,d(x,v)+L-a\}\).

A branch of length \(b\) from \(z\) represents \(y\), since \(a+b=d(u,y)\) and \(L-a+b=d(v,y)\). Thus \(d(x,y)=d_a(x,z)+b\). Only \(z\) is needed to compare exits.

\textbf{Maximum distance to the auxiliary vertex.} Different remote vertices \(y\) may give different values of \(a\). When combining cost bounds we want each side to use only its own distances, without first agreeing on an exit. We therefore maximize \(d_a(x,z)\) over \(a\in[0,L]\). A lower bound at least this large covers all remote terminals. As \(a\) increases, the route via \(u\) gets longer and the route via \(v\) gets shorter. By the triangle inequality they coincide in this interval. Hence
\begin{equation}\label{eq:R}
R_e(x):=\max_{0\le a\le L}d_a(x,z)=\tfrac12(L+d(x,u)+d(x,v)).
\end{equation}

\subsection{A Cost Bound from the Transcript Inequality}\label{sec:bound}
A transmission may help several sessions decode. To avoid double counting, we track what each node knows. Fix a deterministic zero-error protocol of block length \(N\) and put \(h_i=H(X_i)\). A transmission with alphabet \(\mathcal Y\) contributes \(\log_2|\mathcal Y|\) bits to the total load \(B_e\) in both directions on its edge \(e\). To achieve rates \(r\) under capacities \(c\), we require \(h_i/N\ge r_i\) and average loads \(B_e/N\le c_e\)~\cite[Sec.~III-B]{eight}. Thus by Section~\ref{sec:cost} it suffices to prove
\begin{equation}\label{eq:cost}
\sum_e\ell_e B_e\ \ge\ \sum_i h_i d(s_i,t_i).
\end{equation}

\textbf{Redundant information.} The final view \(W_v\) of node \(v\) consists of its source messages and all symbols it sent or received. Write \(W_S=(W_v)_{v\in S}\). For a transmission \(Y:u\to v\), let \(V_Y\) comprise the receiver's source messages and all symbols \(v\) sent or received before \(Y\). The new information at \(v\) is \(b_Y=H(Y\mid V_Y)\).

Apply the chain rule to \(H(W_v)\) in chronological order. The sender's prior view determines each outgoing symbol, so every sending term is zero. Each reception contributes its \(b_Y\). By independence of the source messages,
\begin{equation}\label{eq:views}
\begin{aligned}
H(W_v)&=\sum_{i:s_i=v} h_i+\sum_{Y:\,\cdot\to v} b_Y,\\
\sum_v H(W_v)&=\sum_i h_i+\sum_Y b_Y.
\end{aligned}
\end{equation}

The sum of the individual entropies minus the joint entropy measures redundant information. The transcript inequality~\cite[Lemma~4]{eight} bounds this difference from below. Assign an observation to each node and select transmissions that each endpoint can recover from its own observation. The redundant information in the observations is at least the sum of the new information conveyed by the selected transmissions.

As in~\cite[proof of Cor.~5]{eight}, take the common conditioning variable to be constant. Use \(W_v\) as the observation at each \(v\in S\) and a constant elsewhere. Select all transmissions within \(S\). Each selected symbol appears in both endpoint views \(W_u,W_v\), so
\begin{equation}\label{eq:transcript}
\sum_{v\in S}H(W_v)-H(W_S)
\ge\sum_{Y:u\to v,\ u,v\in S} b_Y .
\end{equation}
See~\cite[proof of Lemma~6]{data} for a related three-party argument.

\textbf{Vertex set weights.} We want the coefficient of each transmission to equal the price of its edge. Unlike partition bounds~\cite{tq,qt20,qt}, we allow overlapping sets. Start with \(\kappa\ge0\) copies of the sum of node entropies and subtract the left side of~\eqref{eq:transcript} with weight \(q_S\ge0\) for each nonempty \(S\). Collecting terms gives a contribution \(q_SH(W_S)\) for each set and a correction \(\lambda_v H(W_v)\) to subtract at each vertex, where \(\lambda_v=\sum_{S\ni v}q_S-\kappa\).

Consider an independent bit initially held by its source. If every vertex in a nonempty set \(T\) knows the bit, every set meeting \(T\) can recover it. From the weight of these sets subtract the corrections at vertices of \(T\). By~\eqref{eq:views}, the initial source bit already contributes \(\kappa\) to \(\kappa\sum_v H(W_v)\), so we also subtract \(\kappa\). This gives
\begin{equation}\label{eq:F}
F(T)=\sum_{S:S\cap T\ne\varnothing}q_S-\sum_{v\in T}\lambda_v-\kappa .
\end{equation}
Auxiliary graphs in this and the next section may have parallel edges. For a connected graph \(G\) with nonnegative edge lengths \(\ell\), the \textbf{diameter} of a nonempty set \(T\subseteq V(G)\) is \(\diam_{d_\ell}(T)=\max_{x,y\in T}d_\ell(x,y)\). Call \((q,\kappa)\) \textbf{feasible} for \((G,\ell)\) if \(\kappa\), all \(q_S\) and all \(\lambda_v\) are nonnegative, \(F(\{u,v\})=\kappa-\sum_{S\supseteq\{u,v\}}q_S=\ell_e\) for every edge \(e=uv\), and \(F(T)\ge\diam_{d_\ell}(T)\) for every nonempty \(T\). Thus \(F(T)\) covers the session distance whenever \(T\) contains both terminals.

We will bound one weighted entropy sum from above by transmission costs and from below by decoded information.
\begin{lem}[Communication cost]\label{lem:entropy}
Let \(G\) be a connected graph with nonnegative edge lengths \(\ell\). If \((q,\kappa)\) is feasible for \((G,\ell)\), every deterministic zero-error protocol on \(G\) satisfies~\eqref{eq:cost}.
\end{lem}
\begin{IEEEproof}
\textbf{Step 1. Count transmissions.} Multiply the sum in~\eqref{eq:views} by \(\kappa\) and subtract the weighted sum of~\eqref{eq:transcript}. A transmission \(Y:u\to v\) is internal precisely to sets containing both endpoints. Hence \(b_Y\) has coefficient \(F(\{u,v\})=\ell_{uv}\) and is at most the number of bits sent. Thus
\begin{equation}\label{eq:phi}
\underbrace{\sum_S q_SH(W_S)-\sum_v\lambda_vH(W_v)}_{\Phi}
\le \kappa\sum_i h_i+\sum_e\ell_e B_e .
\end{equation}

\textbf{Step 2. Count decoded information.} The messages determine \(W_S\), so \(H(W_S)=\sum_i I(X_i;W_S\mid X_{<i})\), where \(X_{<i}=(X_1,\ldots,X_{i-1})\). Fix \(i\) and denote its summand by \(I_S\).

To count partial information, set \(T_t=\{v:I_{\{v\}}\ge t\}\) for \(0<t\le h_i\). Independence and exact decoding put both terminals in every \(T_t\). Now
\begin{equation}\label{eq:layers}
I_S\ge\max_{v\in S}I_{\{v\}}=\int_0^{h_i}\mathbf1_{\{S\cap T_t\ne\varnothing\}}\,dt.
\end{equation}
For singletons this is an equality, so the negative corrections are exact. By~\eqref{eq:F},
\begin{equation}\label{eq:decoded}
\begin{aligned}
\sum_S q_S I_S-\sum_v\lambda_v I_{\{v\}}
&\ge\int_0^{h_i}(\kappa+F(T_t))\,dt\\
&\ge h_i(\kappa+d(s_i,t_i)).
\end{aligned}
\end{equation}
Sum over \(i\), apply~\eqref{eq:phi} and cancel \(\kappa\sum_i h_i\).
\end{IEEEproof}

\subsection{Combining Cost Bounds at a Separating Pair}\label{sec:glue}
A component may meet several others, each with many remote terminals. We need one choice of weights that still works when all their auxiliary vertices are present.

\textbf{Stability.} Start with feasible weights on \((G,\ell)\). For an edge \(e=uv\) in \(\mathcal A\), keep \(e\) and add a path \(uzv\) through a new vertex \(z\). Put \(L=\ell_e\), choose \(a\in[0,L]\) and give the two segments lengths \(a,L-a\). We may select an edge repeatedly and choose \(a\) independently each time. After any finite number of additions, denote the extended graph, lengths and distances by \(G^+,\ell^+,d^+\).

To represent an external vertex attached through \(u,v\), insert \(z\) into every set containing both endpoints. Give \(\{u,z\},\{v,z\}\) weights \(L-a,a\), respectively, keeping \(\kappa\) fixed. The weights are \textbf{stable} on \(\mathcal A\) if every such extension is feasible for \((G^+,\ell^+)\).

\textbf{What remains to be checked.} Add one vertex \(z\) and write \(F^+\) for the extended function. We first verify the corrections and edge equalities to isolate the diameter bounds that still need proof. In set operations write \(e\) for \(\{u,v\}\). Since \(F(e)=L\), sets containing \(e\) weigh \(\kappa-L\). The new pairs raise the total weight covering \(z\) to \(\kappa\), so \(\lambda_z=0\). Only \(\lambda_u,\lambda_v\) increase, by \(L-a,a\), respectively. These increases cancel the contributions of the new pairs on every nonempty old set \(T\), giving \(F^+(T)=F(T)\). Sets containing \(u,z\) weigh \(\kappa-a\), so \(uz\) also attains equality, as does \(zv\).

The new path and the original edge have equal length, preserving old distances. Thus only sets containing \(z\) need a diameter bound. We have \(F^+(\{z\})=0\). For nonempty old \(T\), write \(Tz=T\cup\{z\}\). To compare the increases in \(F\) and diameter, note that sets containing \(e\) but missing \(T\) now contribute \(Q_e(T)=\sum_{S\supseteq e,\,S\cap T=\varnothing}q_S\). Counting also the new pairs missing \(T\), we obtain from~\eqref{eq:F}
\begin{equation}\label{eq:inc}
F^+(Tz)-F(T)=
\begin{cases}
0 & T\cap e=e,\\
a & T\cap e=\{u\},\\
L-a & T\cap e=\{v\},\\
L+Q_e(T) & T\cap e=\varnothing .
\end{cases}
\end{equation}
\textbf{Several auxiliary vertices.} Both the gluing argument and the proof of stability on the rim will use~\eqref{eq:inc} for an arbitrary auxiliary vertex. Each old set receives exactly the new vertices on the original edges it contains. No new pair contains both endpoints of an original edge, so it never acquires another vertex. Hence the final weights are independent of the order of additions, and we may regard any chosen vertex as the last one added.

Return to the case \(L=d(u,v)\) in Section~\ref{sec:aux}. If \(T\) contains both endpoints or neither, \eqref{eq:inc} makes \(F^+(Tz)\) independent of \(a\). Under stability we can fix all other additions and vary \(a\) over \([0,L]\). The same \(F^+(Tz)\) bounds \(d^+(x,z)\) from above throughout, so \(F^+(Tz)\ge R_e(x)\) for each \(x\in T\). Each side can therefore control \(R_e(x)\) using only its own distances.

\begin{thm}[Combining weights]\label{th:join}
Let \(G_1,G_2\) be connected graphs whose only common vertices are \(u,v\) and whose only common edge is \(e=uv\). Its length \(L\) equals the distance between \(u\) and \(v\) in both graphs. If each \(G_i\) has feasible weights stable on \(\mathcal A_i\ni e\), their union has feasible weights stable on \(\mathcal A_1\cup\mathcal A_2\) with \(F(T)=F_i(T)\) for every nonempty \(T\subseteq V(G_i)\), \(i=1,2\).
\end{thm}
\begin{IEEEproof}
The shared edge replaces detours through the other side, preserving internal distances.

\textbf{Step 1. Preserve the bounds on each side.} Write \(V_i=V(G_i)\). To count a set containing \(e\) whenever a vertex across the separator is selected, extend it by the entire opposite side. Retain its weight, adding coincident weights. Since \(F_i(e)=L\), such sets on side \(i\) weigh \(\kappa_i-L\ge0\). With \(\kappa=\kappa_1+\kappa_2-L\ge0\), the corrections off \(e\) are unchanged and \(\lambda_w=\lambda_w^1+\lambda_w^2+L\) for \(w\in e\).

For nonempty \(T\subseteq V_1\), put \(D=T\cap e\). If \(D=\varnothing\), exactly the sets from side two containing \(e\) meet \(T\) after extension. Their weight \(\kappa_2-L\) cancels the increase in \(\kappa\). Otherwise, precisely the sets from side two originally meeting \(D\) contribute. Subtracting the increases in the corrections and the constant term in~\eqref{eq:F} gives \(F(T)-F_1(T)=F_2(D)-(|D|-1)L\). This is zero for a singleton since \(F_2(\{w\})=0\), and for \(D=e\) since \(F_2(e)=L\). Thus \(F(T)=F_1(T)\). The same argument applies on side two, so every original edge still attains equality.

\textbf{Step 2. Bound distances across the pair.} For \(x,y\) on opposite sides the shorter route via \(u\) or \(v\) gives \(d(x,y)\). The average of the two route lengths splits as \(R_e(x)+R_e(y)-L\) by~\eqref{eq:R}.

Take nonempty \(A\subseteq V_1\setminus e\), \(B\subseteq V_2\setminus e\), and put \(T=A\cup B\). Write \(Q_i\) for \(Q_e\) on side \(i\). The extension counts previously missed sets of weights \(Q_1(A),Q_2(B)\). The change in the constant term contributes \(L\). Add an auxiliary vertex \(z_i\) on each side and write \(F_i^+\) for its extended function. By~\eqref{eq:inc},
\begin{equation}\label{eq:join}
\begin{aligned}
F(T)&=F_1(A)+F_2(B)+Q_1(A)+Q_2(B)+L\\
    &=F_1^+(Az_1)+F_2^+(Bz_2)-L.
\end{aligned}
\end{equation}
If endpoints are selected, the corrections there give
\begin{align}
F(Tuv)&=F_1(Auv)+F_2(Buv)-L,\label{eq:both}\\
F(Tw)&=F_1(Aw)+F_2(Bw)\qquad(w=u,v).\label{eq:single}
\end{align}
For \(x\in A\), stability bounds both \(F_1^+(Az_1)\) and \(F_1(Auv)=F_1^+(Auvz_1)\) below by \(R_e(x)\). Likewise for \(y\in B\). Thus with neither or both endpoints we cover the average, and with just \(w\) we cover the route via \(w\).

For distances within side one, if neither endpoint is selected, \(F_1^+(Az_1)\ge F_1(A)+L\) by~\eqref{eq:inc} and \(F_2^+(Bz_2)\ge0\). Hence~\eqref{eq:join} gives \(F(T)\ge F_1(A)\). With both endpoints selected, \(F_2(Buv)\ge L\) offsets the subtraction in~\eqref{eq:both}, giving \(F(Tuv)\ge F_1(Auv)\). With only \(w\) selected, \(F_2(Bw)\ge0\) in~\eqref{eq:single}. The same bounds hold on side two by symmetry.

\textbf{Step 3. Preserve stability.} Add all requested paths first, assigning additions on \(e\) to side one. The new vertices are distinct, so \(G_1^+,G_2^+\) still share only \(u,v\) and the edge \(e\). The distance between \(u,v\) remains \(L\) on both sides. Stability allows a further path on \(e\) on each side. Thus the first two steps still give feasible weights.

To compare the two orders of addition and gluing, consider a new vertex on an edge \(f\) of side one. Exactly the sets from side two containing \(e\) contain both endpoints of \(f\) after gluing and hence receive the new vertex. If \(f=e\) or \(f\) is parallel to \(e\), the condition is again to contain both \(u,v\). Neither new pair on side one contains both, so neither extends to side two. The argument is symmetric. Thus the two orders give identical weights even for repeated additions on an edge.
\end{IEEEproof}
\section{Stable Weights for Each Component}\label{sec:main}
By Theorem~\ref{th:join} we need simultaneous stability on all virtual edges of each component. We first decompose distances into two kinds of metrics and then construct weights for each.

Each bipartition of the vertex set defines a \textbf{cut metric}, zero within each part and one between parts. Parallel bundles and cycles need only cut metrics. For wheels we also use \textbf{\(K_{2,3}\)-metrics}. Label each vertex by a vertex of the complete bipartite graph \(K_{2,3}\) with unit edge lengths. The distance between two vertices is the shortest-path distance between their labels, zero for equal labels, one for labels in different parts and two for distinct labels in the same part.

\subsection{Decomposing Wheel Distances}
Karzanov decomposed five-point metrics~\cite{kar} and distances on a common hole in three-hole planar graphs~\cite{kar94,karthree} using cuts and \(K_{2,3}\)-metrics. Liu et al.~\cite[Th.~3]{metric} applied this method to undirected multiple-unicast networks. Here an auxiliary vertex may need distances to every rim vertex. We therefore decompose all pairwise distances at once, keeping the cyclic order needed for stability.

\begin{lem}\label{lem:metric}
On a wheel with nonnegative edge lengths, the shortest-path semimetric is a nonnegative linear combination of cut metrics and \(K_{2,3}\)-metrics of the following form. Label the hub \(h\) and partition the rim cyclically into four nonempty intervals \(U,A,V,B\). Each rim vertex takes the label of its interval. The two parts of \(K_{2,3}\) are \(\{U,V\}\) and \(\{h,A,B\}\).
\end{lem}
Lay out the rim on a circle according to edge lengths. Two rim vertices can reach one another along a shorter arc or via the hub. To express the shorter of these routes by cuts, we would like to center an arc at each rim vertex. For disjoint arcs, half the length of their symmetric difference is the sum of their radii, corresponding to the hub route. If the arcs overlap partially only along the shorter route, this quantity equals the shorter arc length between their centers.

If we use distances to the hub as radii, two antipodal vertices may have radii summing to more than a semicircle. Their arcs may then overlap in both directions. We first separate this excess and apply the arc construction to the remaining distances.
\begin{IEEEproof}
\textbf{Step 1. Separate the excess via the hub.} If the rim has length zero, one cut isolating the hub suffices. Otherwise draw the rim on a circle of circumference \(2m\). For each rim vertex \(x\), mark the point \(\bar x\) half a turn away. If it lies inside a rim edge, subdivide there, retaining the segment lengths and adding no spoke. This preserves all old distances. Work on the resulting finite set of positions, treating vertices at the same position as distinct. Write \(a(x,y)\) for shorter arc length and \(p(x)\) for distance to the hub in the subdivided wheel. A path avoiding the hub has length at least \(a(x,y)\), attained along the rim. A path through the hub has length at least \(p(x)+p(y)\), and concatenating two shortest paths to the hub gives a walk of this length. Thus
\begin{equation}\label{eq:wheel}
d(x,y)=\min\{a(x,y),p(x)+p(y)\}.
\end{equation}

At antipodes the rim route has length \(m\). Split any excess of the hub route equally between its ends. Set
\begin{equation}\label{eq:excess}
b(x)=\tfrac12\max\{0,p(x)+p(\bar x)-m\},\qquad f=p-b.
\end{equation}
Thus \(f(x)+f(\bar x)\le m\), with equality when \(b(x)>0\). Reserve \(c=\min b\) for the cut isolating the hub. The remainder \(g=b-c\) is antipodally symmetric and vanishes at two antipodes.

To shorten the rim while controlling the change in \(f\), we need a joint bound on the changes in \(f\) and \(g\). By~\eqref{eq:excess}, \(f+b=p\) and \((f-b)(x)=p(x)-2b(x)=\min\{p(x),m-p(\bar x)\}\). The change in \(p\) is bounded by the arc length. Since taking antipodes preserves arc length, the same holds for \(m-p(\bar x)\) and its minimum with \(p(x)\). Put \(s=f(x)-f(y)\) and \(t=b(x)-b(y)\). Subtracting the constant \(c\) gives \(t=g(x)-g(y)\). Applying \(\max\{|s+t|,|s-t|\}=|s|+|t|\) to the changes in \(f+b\) and \(f-b\) gives
\begin{equation}\label{eq:var}
|f(x)-f(y)|+|g(x)-g(y)|\le a(x,y).
\end{equation}

\textbf{Step 2. Shorten the rim.} Shorten each segment by the absolute change in \(g\), leaving enough length for the change in \(f\) by~\eqref{eq:var}. Let \(V_{xy}\) be the total reduction along the shorter arc \(xy\). Each semicircle with endpoints in the subdivision contains one segment from each antipodal pair. Paired segments lose equal lengths, so each such semicircle loses the same \(M\). Set \(m'=m-M\). In a semicircle containing the shorter arc \(xy\), the rest loses at most its original length by~\eqref{eq:var}. Thus \(M-V_{xy}\le m-a(x,y)\). It follows that \(a'(x,y)=a(x,y)-V_{xy}\le m'\), so the chosen arc remains a shorter arc.

Deduct half the semicircle loss from each end of a hub route, putting \(r_x=f(x)-M/2\). We claim
\begin{equation}\label{eq:split}
d(x,y)=V_{xy}+\min\{a'(x,y),r_x+r_y\}.
\end{equation}

Take the semicircle from \(x\) through \(y\) to \(\bar x\). Write \(a=a(x,y)\) and \(V=V_{xy}\). If \(b(z)>0\) at some vertex on \(y\bar x\), sum~\eqref{eq:var} along \(yz\) and the arc \(\bar z x\) antipodal to \(z\bar x\). Their lengths sum to \(m-a\) and their reductions to \(M-V\). Since \(f(z)+f(\bar z)=m\),
\begin{align}
|f(y)-f(z)|+|f(x)-f(\bar z)|&\le m-a-(M-V),\label{eq:arcs}\\
f(x)+f(y)&\ge a+M-V .\label{eq:sumf}
\end{align}
Thus \(p(x)+p(y)\ge a\) and \(r_x+r_y\ge a-V\). The rim realizes both minima. Otherwise \(b\) vanishes throughout \(y\bar x\), including \(y,\bar x\), so \(b(x)=0\), \(c=0\) and \(V=M\). Both routes lose \(M\), again proving~\eqref{eq:split}. For \(x=y\) we may use either semicircle from \(x\) to \(\bar x\). Since \(V_{xx}=a'(x,x)=0\), \eqref{eq:split} gives \(0=\min\{0,2r_x\}\), hence \(r_x\ge0\).

\textbf{Step 3. Recover the reduction with \(K_{2,3}\)-metrics.} List the distinct values of \(g\) as \(0=t_0<\cdots<t_k\). At level \(j>0\), pair each maximal run of vertices with \(g\ge t_j\) with its antipodal run. The antipodal zeros keep each run shorter than a semicircle. For each pair \(A,B\), label the intervening intervals \(U,V\) in cyclic order \(U,A,V,B\). Each gap contains a zero. Assign \emph{one} \(K_{2,3}\)-metric of weight \(\Delta_j=t_j-t_{j-1}\) to the pair.

Fix a pair \(A,B\). The four segments crossing the boundaries of the intervals form two antipodal pairs. On each segment the endpoint values of \(g\) lie on different sides of the threshold, so its original length is positive by~\eqref{eq:var}. An arc containing both segments of an antipodal pair has length at least \(m\) plus the length of one of them. Thus a shorter arc crosses at most two boundaries. By cyclic order, it crosses zero, one or two for equal, adjacent or opposite labels, respectively, exactly their distance.

At level \(j\), a segment \(pq\) crosses a boundary exactly when just one endpoint reaches the threshold. Only the pair containing that endpoint contributes. Summing gives
\begin{equation}\label{eq:levels}
\sum_{j=1}^k\Delta_j
 \big|\mathbf1_{\{g(p)\ge t_j\}}-\mathbf1_{\{g(q)\ge t_j\}}\big|
 =|g(p)-g(q)|.
\end{equation}
Summing along \(xy\) gives \(V_{xy}\). Each pair contributes twice on a semicircle with endpoints in the subdivision, so all weights sum to \(M/2\). The hub distance is one plus an extra unit on \(A\cup B\). Each level up to \(g(x)\) supplies that extra unit once, giving \(M/2+g(x)\) in total. Deducting this and \(c\) from \(p(x)\) leaves \(r_x\).

\textbf{Step 4. Represent the remainder by cuts.} We have \(0\le r_x\le r_x+r_{\bar x}\le m'\), so if \(m'=0\) nothing remains. Otherwise give \(x\) the arc of radius \(r_x\) centered at its new position and the hub the empty set. Split the circle at arc endpoints. Each segment covered by at least one arc defines a cut by membership in the arcs, weighted by half its length. This gives hub distance \(r_x\) and half the symmetric difference for two rim vertices.

Summing~\eqref{eq:var} gives \(|r_x-r_y|\le a'(x,y)\). Applying this to \(\bar x,y\) gives
\begin{equation}\label{eq:radii}
r_x+r_y\le m'+a'(\bar x,y)=2m'-a'(x,y),
\end{equation}
ruling out positive overlap along the longer route. Unroll the arcs into intervals with centers \(a'=a'(x,y)\) apart. Since \(|r_x-r_y|\le a'\), their overlap has length \(\max\{0,r_x+r_y-a'\}\). Half the length of their symmetric difference is therefore \(\min\{a',r_x+r_y\}\), as required by~\eqref{eq:split}.

Finally restrict to the original vertices. An entire interval may consist of antipodes inserted in Step 1. Keep a \(K_{2,3}\) term if all four intervals remain nonempty. Otherwise, to meet the nonemptiness requirement in the lemma, we express the restricted term by cuts. If either \(U\) or \(V\) is absent, the induced metric on the remaining labels embeds in a unit star with at most three arms. If both remain, at most two labels remain in the other part, and the induced metric embeds in a unit four-cycle. Cutting individual arms or the two pairs of opposite edges gives the desired cut metrics.
\end{IEEEproof}

\subsection{Stability on the Rim}
Distances between old vertices add across the decomposition. Auxiliary vertices can change the shortest route in each term. We will use the same two routes in every term and bound their average.

\begin{lem}\label{lem:wheel}
Let \(G\) be a wheel or a cycle with nonnegative lengths \(\ell\) satisfying \(\ell_{uv}=d_\ell(u,v)\) on every edge. Then \((G,\ell)\) admits feasible weights simultaneously stable on all rim edges of the wheel or all edges of the cycle, respectively.
\end{lem}
\textbf{A three-vertex example.} Take a triangle with \(d(x,u)=d(x,v)=1\), \(d(u,v)=2\). Its distance is the sum of the cuts isolating \(u\) and \(v\). Add a midpoint \(z\) on \(uv\) and denote the extended distance by \(d^+\). In each cut \(x\) is at distance zero from a different endpoint, so the two midpoint distances sum to \(1/2+1/2=1\). Yet \(d^+(x,z)=2\). Averaging the routes via \(u,v\) gives one per cut and two in total.

\begin{IEEEproof}
\textbf{Step 1. Extend each term consistently.} Write \(d=\sum_j\alpha_jd_j\), \(\alpha_j>0\), using Lemma~\ref{lem:metric} for wheels. Cycles need only cuts~\cite{cf}. For vertices at distance \(\delta\), the starting positions of semicircles separating them have length \(2\delta\), so integrate with density \(1/2\). Only finitely many cuts arise since a cut changes only at a vertex or its antipode. Zero circumference gives the zero metric.

Give each edge \(uv\) length \(d_j(u,v)\) in term \(j\). For an original shortest path \(P\) from \(x\) to \(y\), let \(\ell_j(P)\) denote its length in term \(j\). Then
\begin{equation}\label{eq:path}
0=\ell(P)-d(x,y)=\sum_j\alpha_j\bigl(\ell_j(P)-d_j(x,y)\bigr).
\end{equation}
Each difference is nonnegative by the triangle inequality. Thus \(P\) realizes the distance in every term.

We will choose weights \((q_j,\kappa_j)\) and sum them with coefficients \(\alpha_j\). After adding any finite number of auxiliary vertices, write \(d^+\) for the extended distance and \(F^+,F_j^+\) for the extended functions. For \(z\) on \(e=uv\) put \(L_j=d_j(u,v)\). Use the same fraction \(\theta=a/L\) in every term (zero if \(L=0\)), taking \(a_j=\theta L_j\). The new weights satisfy
\begin{equation}\label{eq:weights}
\sum_j\alpha_j a_j=a,\qquad \sum_j\alpha_j(L_j-a_j)=L-a.
\end{equation}
Inserting \(z\) into sets containing \(e\) depends only on membership. Thus after any number of additions,
\begin{equation}\label{eq:extend}
F^+(T)=\sum_j\alpha_j F_j^+(T).
\end{equation}

\textbf{Step 2. Reduce to a diameter pair.} Induct on the number of auxiliary vertices in a nonempty set \(T\). Step 3 verifies the base case of original vertices only. Singletons have \(F^+=0\). Retain all original vertices of \(T\) and a pair realizing its diameter, choosing the same vertex twice if the diameter is zero. Discard the other auxiliary vertices. The set stays nonempty and its diameter is unchanged. Since \(\lambda_z=0\) for every discarded vertex, the deletion cannot increase \(F^+\). Thus it suffices to prove the bound for the remaining set.

Suppose \(z\in T\) and \(T\) contains \(u\) but not \(v\) among its endpoints. Additions commute, so we may regard \(z\) as the last vertex added. Even if another auxiliary vertex remains, \eqref{eq:inc} gives \(F^+(T)-F^+(T\setminus\{z\})=a\). For every remaining \(y\), we have \(d^+(z,y)\le a+d^+(u,y)\), so deleting \(z\) reduces the diameter by at most \(a\). The induction hypothesis applies. The case of \(v\) is symmetric. Thus at most two auxiliary vertices remain, with both or neither endpoint present for each.

\textbf{Step 3. Choose the weights.} Work within one term, suppressing \(j\). For a cut take \(\kappa=1\) and unit weight on each side. Then \(F\) equals the diameter on old sets.

For the unit \(K_{2,3}\) cost bound see~\cite[Cor.~1]{reduction} and for related results see~\cite{jain,hkl06,ks,vt}. Start with \(\kappa=2\) and unit weight on the endpoint pair of each of the six edges of \(K_{2,3}\). If \(U\) contains two distinct vertices, replacing labels by entire intervals puts them in three common sets, giving \(F=2-3=-1\). Since the four nonempty intervals occur in the order \(U,A,V,B\), there are unique vertices \(u_*\in U\) and \(v_*\in V\) adjacent to \(A\) on the rim. To remove the excess coverage while preserving the two rim edges entering and leaving \(A\), replace \(U\) in \(U\cup A\) by \(\{u_*\}\) and \(V\) in \(V\cup A\) by \(\{v_*\}\). Give unit weight to each of the resulting six sets
\begin{equation}\label{eq:sets}
\begin{aligned}
S_1&=U\cup\{h\},& S_2&=V\cup\{h\},\\
S_3&=U\cup B,& S_4&=V\cup B,\\
S_5&=A\cup\{u_*\},& S_6&=A\cup\{v_*\}.
\end{aligned}
\end{equation}
The table lists the sets containing each vertex.
\begin{center}
\small
\setlength{\tabcolsep}{2.25pt}
\begin{tabular*}{\columnwidth}{@{\extracolsep{\fill}}lccccccc@{}}
\hline
Vertex & \(U\setminus\{u_*\}\) & \(u_*\) & \(V\setminus\{v_*\}\) & \(v_*\) & \(A\) & \(B\) & \(h\)\\
Sets & \(1,3\) & \(1,3,5\) & \(2,4\) & \(2,4,6\) & \(5,6\) & \(3,4\) & \(1,2\)\\ \hline
\end{tabular*}
\end{center}

Only \(u_*,v_*\) have \(\lambda=1\). All other vertices have \(\lambda=0\). Thus \(F(T)\) counts distinct indices represented in \(T\), minus \(2+|T\cap\{u_*,v_*\}|\). Rim neighbors in one interval share two indices. The only positive rim edges cross the four interval boundaries. In the order \(UA,AV,VB,BU\), their endpoints share exactly one index each, respectively \(5,6,4,3\). A rim vertex shares one index with the hub if it lies in \(U\) or \(V\), and none otherwise. Hence every edge attains equality.

If \(T\cap\{u_*,v_*\}=\varnothing\), distinct labels in the same part have disjoint index pairs, and labels in different parts use at least three indices together. Thus \(F\) covers the diameter. If \(u_*\in T\) and \(T\) meets \(V\), count \(u_*\) and a vertex of \(T\cap V\), choosing \(v_*\) if present. Their indices are disjoint and each contributes two after correction. No further penalty remains, so \(F(T)\ge2\). If \(T\) contains \(u_*\) but misses \(V\), the labels \(A,B,h\) supply distinct new indices \(6,4,2\), respectively. One such label requires distance one, two require two. The case of \(v_*\) is symmetric.

If an edge has length zero in this term, its endpoints have the same label and the two new pairs have zero weight. In a cut the new vertex belongs to the same side as its endpoints. In a \(K_{2,3}\) term it inherits their two common indices, namely \(\{1,3\},\{5,6\},\{2,4\},\{3,4\}\) for \(U,A,V,B\), respectively. Its correction is zero, so the argument for original vertices still applies to these new vertices of the same label.

\textbf{Step 4. Bound the distance from an auxiliary vertex to an original vertex.} If an auxiliary vertex \(z\) and an original vertex \(x\) realize the diameter, Step 2 leaves only original vertices besides \(z\). The argument also allows auxiliary vertices on edges of length zero in this term to count as original vertices of their label, as needed in Step 5. Let \(e=uv\) be the edge for \(z\) and put \(T_0=T\setminus\{z\}\). By Step 3, \(F^+(T_0)\) bounds the diameter of \(T_0\) in this term from above.

To sum the bounds we need \(F^+(T)\ge R_e(x)\). If \(\ell_e=0\) in this term, \(z\) has the label of \(u\) and Step 3 gives the required bound \(R_e(x)=d(x,u)\). Suppose \(\ell_e>0\). By Step 2 both endpoints are present or neither is. In a cut, \(R_e(x)=1\). With both endpoints present the old diameter suffices, and with neither present~\eqref{eq:inc} adds one.

In a \(K_{2,3}\) term, \(R_e(x)\) is one on the endpoint labels and two elsewhere. With both endpoints present their distances to \(x\) already cover it. With neither, the increment is at least one. Since \(F^+(T_0)\) is a nonnegative integer, only \(F^+(T_0)=0\) with \(x\) of a third label needs checking. Then \(T_0\) has diameter zero, so all its vertices have the label of \(x\). They miss the unique set containing \(e\), so \(Q_e(T_0)=1\) and the increment is two.

\textbf{Step 5. Bound the distance between auxiliary vertices.} For \(z,z'\) on distinct edges \(e=uv,f=st\) of the rim or cycle, with endpoints in cyclic order \(u,v,s,t\), take the routes via \(u,t\) and \(v,s\). The four segments to the endpoints together have length \(\ell_e+\ell_f\), so the routes have average length
\begin{equation}\label{eq:pair}
R_{ef}=\tfrac12\bigl(\ell_e+\ell_f+d(u,t)+d(v,s)\bigr).
\end{equation}
We need \(F^+(T)\ge R_{ef}\). Of the two matchings between the endpoint pairs, this one minimizes the distance sum in every term. By Step 1 the lengths \(d_j(u,v)\) on the original edges realize \(d_j\), so we can use the same plane embedding in each term. For four distinct endpoints, \(u,s\) alternate with \(v,t\) on the outer face. Hence shortest paths from \(u\) to \(s\) and from \(v\) to \(t\) intersect. Swapping tails~\cite[proof of Th.~9, Case~1]{sd} gives the Kalmanson inequality~\cite{kalm,cf}
\begin{equation}\label{eq:kalmanson}
d(u,t)+d(v,s)\le d(u,s)+d(v,t).
\end{equation}
For adjacent edges this follows by the triangle inequality. Thus any upper bound obtained with either matching also holds for the fixed matching \(ut,vs\) in~\eqref{eq:pair}. The routes we average can stay the same across all terms.

If exactly one edge has length zero in this term, say \(\ell_f=0\), then \(s,t\) have the same label and \(R_{ef}=R_e(s)\). Treat \(z'\) as an original vertex of that label and apply Step 4. If both lengths are zero, Step 3 covers \(R_{ef}=d(u,s)\). If both lengths are positive, both equal one. In a cut, both edges cross the cut, so we can pair endpoints on the same side for a distance sum of zero. Hence \(R_{ef}=1\). In a \(K_{2,3}\) term, each edge joins the two parts, so we can pair endpoints in opposite parts for a distance sum of two. Hence \(R_{ef}\le2\).

With both lengths positive and old vertices present, Step 4 handles cuts since adding \(z'\) cannot decrease \(F\). In \(K_{2,3}\), if both edges have both endpoints present, at least three labels occur, two in the same part. Thus the old diameter is two. If neither has endpoints present, each increment is at least one. Otherwise the old diameter and the other increment are each at least one. For the pair alone,
\begin{equation}\label{eq:pairF}
F^+(\{z,z'\})=\kappa-\sum_{S\supseteq e\cup f}q_S,
\end{equation}
since only old sets containing both edges acquire both vertices. This gives one for a cut. In a \(K_{2,3}\) term, Step 3 identifies \(S_5,S_6,S_4,S_3\) as the unique sets containing the respective boundary edges. No set contains both edges, so the value is two.

On the same edge the two routes via its endpoints average \(\ell_e\). Equation~\eqref{eq:pairF} with \(e=f\) gives exactly \(\ell_e\). With old vertices present, either the old diameter or the first increment covers \(\ell_e\).

\textbf{Step 6. Sum the bounds.} Restore the index \(j\) on each bound. For a diameter pair on distinct edges, the fixed pairing gives
\begin{equation}\label{eq:diam}
\begin{aligned}
F^+(T)&=\sum_j\alpha_j F_j^+(T)\ge\sum_j\alpha_j R_{ef,j}\\
      &=R_{ef}\ge d^+(z,z'),
\end{aligned}
\end{equation}
since the shorter route is at most the average. For a single auxiliary endpoint use \(R_e(x)\), and for a repeated edge use \(\ell_e\). Old distances and edge equalities add directly. This proves simultaneous stability.
\end{IEEEproof}

\subsection{Proof of Theorem~\ref{th:main}}
We combine the local bounds to cover sessions crossing several separating pairs.
\begin{IEEEproof}
\textbf{Preserve distances within each component.} Give the minimal counterexample \(G\) arbitrary nonnegative edge lengths. Reduce them to endpoint distances and apply Lemma~\ref{lem:structure}. Distances between original vertices are unchanged. Each new star edge is also a shortest path between its endpoints. For example, a route from the center \(x\) to \(a\) starting via \(b\) has length at least \(\ell_{xb}+\ell_{ba}=\ell_{xa}+2\ell_{xb}\ge\ell_{xa}\), where \(\ell_{ba}\) is the old triangle edge length. The same holds starting via \(c\).

Give virtual edges their endpoint distances in the transformed graph. Every excursion of a shortest path outside a component can be replaced by a virtual edge of no greater length. Conversely, every virtual edge expands to an equal-length path in the transformed graph. Thus distances within each component agree with the corresponding global distances, and every edge has length equal to its endpoint distance in the component.

\textbf{Simultaneous stability on parallel edges.} By Lemma~\ref{lem:wheel}, cycles and wheels admit weights simultaneously stable on all their virtual edges. In a parallel bundle every edge has the same endpoints \(u,v\) and length \(L\). Set \(\kappa=q_{\{u\}}=q_{\{v\}}=L\) and all other weights to zero. Then \(F(\{u,v\})=L\) and \(F\) vanishes on singletons.

Add any finite number of paths \(uz_iv\) of lengths \(a_i,L-a_i\) on arbitrary edges, allowing repetitions. No original set of positive weight contains both \(u,v\), so each addition simply gives \(\{u,z_i\}\) and \(\{v,z_i\}\) weights \(L-a_i,a_i\), respectively. For nonempty \(T\), put \(Z=\{i:z_i\in T\}\). By~\eqref{eq:F},
\begin{equation}\label{eq:bundle}
F^+(T)=
\begin{cases}
(|Z|-1)L & T\cap\{u,v\}=\varnothing,\\
\sum_{i\in Z}a_i & T\cap\{u,v\}=\{u\},\\
\sum_{i\in Z}(L-a_i) & T\cap\{u,v\}=\{v\},\\
L & T\cap\{u,v\}=\{u,v\}.
\end{cases}
\end{equation}
All distances are at most \(L\). In particular, between two auxiliary vertices the routes via \(u\) and \(v\) have total length \(2L\). Thus with neither endpoint present the diameter is zero for \(|Z|=1\), and otherwise the first line gives at least \(L\). With both endpoints present the last line suffices. With just one endpoint present, the route between any two selected vertices via that endpoint costs at most the corresponding sum. Thus \(F^+(T)\) always covers the diameter. The extension rule in Section~\ref{sec:glue} preserves nonnegative corrections and edge equalities, proving simultaneous stability.

\textbf{Combine the bounds along the tree.} Identify each pair of virtual edges as a shared edge and apply Theorem~\ref{th:join} successively. Distinct parallel virtual edges are identified separately with their own mates. They have equal lengths, and stability allows repeated additions between the same endpoints. The unprocessed virtual edges remain simultaneously stable after each step, so we can continue through the entire tree.

The retained virtual edges carry no traffic and do not change distances. The star centers preserve forwarding cost. Thus Lemma~\ref{lem:entropy} gives~\eqref{eq:cost} for the original protocol. Divide by the block length \(N\) and use \(h_i/N\ge r_i\) and \(B_e/N\le c_e\) from Section~\ref{sec:bound} to obtain \(\sum_i r_i d(s_i,t_i)\le\sum_e c_e\ell_e\). Reducing lengths to endpoint distances preserves the left side and cannot increase the right side, so the inequality holds for arbitrary nonnegative lengths. By the cost formulation in Section~\ref{sec:cost} and closure of the capacity regions, every rate vector achievable by coding on \(G\) is achievable by fractional routing, a contradiction.
\end{IEEEproof}

\spaceskip=0pt
\section{Conclusion}
In undirected graphs, a coding advantage requires a \(K_{3,3}-e\) minor. Excluding this minor forces wheels in the decomposition to meet other components only along their rims. This lets us combine component cost bounds while charging sessions across components their full original distances.

The minimum treewidth for a coding advantage is three. Graphs of treewidth at most two exclude \(K_4\)~\cite[Sec.~5]{bod} as a minor. They also exclude \(K_{3,3}-e\), since this graph is obtained by subdividing two opposite edges of \(K_4\) once each and thus contains \(K_4\) as a minor. A planar graph of treewidth three admits a coding advantage even with zero-error linear codes~\cite{planar}.

Minor monotonicity and the graph minor theorem yield finitely many minimal counterexamples. Together with a recent planar example, this proves the existence of a deterministic linear-time test. Every minimal counterexample contains \(K_{3,3}-e\) as a minor, yet \(K_{3,3}-e\) itself admits no coding advantage. Finding the complete list and thus an explicit algorithm remains open.

\section*{Acknowledgment}
The authors posed the problem, chose the proof strategy and led the revisions. They used OpenAI's ChatGPT and Codex to help review the literature, explore proof ideas, derive and check mathematical arguments, draw the figure and revise the manuscript. The authors take responsibility for its accuracy, originality and integrity.
\IEEEtriggeratref{24}

\end{document}